\documentclass[
  reprint,
  nofootinbib,
  nobibnotes,
  amsmath,amssymb,
  aps,pre,
  floatfix,
]{revtex4-2}

\usepackage{graphicx}
\usepackage{bm}
\usepackage{mathtools}
\usepackage[T1]{fontenc}
\usepackage{microtype}

\newcommand{\RR}{\mathbb{R}}
\newcommand{\sgn}{\operatorname{sgn}}
\newcommand{\adj}{\operatorname{adj}}
\newcommand{\rank}{\operatorname{rank}}
\newcommand{\diag}{\operatorname{diag}}
\newcommand{\bi}[1]{\bm{\mathrm{#1}}}
\newcommand{\angles}[2]{\langle #1,#2\rangle}

\begin{document}

\title{Oriented Gram configurations of degree-4 rigid-origami vertices}
\author{Hibiki Totsuka}
\email{totsuka@mosk.tytlabs.co.jp}
\affiliation{Toyota Central R\&D Labs., Inc., Nagakute, Aichi 480-1192, Japan}
\date{\today}
\begin{abstract}
We formulate an oriented Gram representation of the configuration space of general degree-4 rigid-origami vertices using crease-vector inner products and signed minors.
It compactly characterizes fold-angle relations, detects spherical-quadrilateral self-intersection, identifies developed and flat-folded states, and classifies folding modes.
We also identify pseudo-developed states that arise when a Euclidean vertex becomes non-Euclidean with angular defect $K$ and locally minimize a nonplanarity measure defined using signed minors.
The resulting local minimum scales as $|K|$ as $K\to0$.
\end{abstract}
\maketitle

%%%%%%%%%%%%%%%%%%%%%%%%%%%%%%%%%%%%%%%%%%%%%%%%%%%%%%%%%%%%%%%%%%%%%%%%%%%%%%
%%%%%%%%%%%%%%%%%%%%%%%%%%%%%%%%%%%%%%%%%%%%%%%%%%%%%%%%%%%%%%%%%%%%%%%%%%%%%%
%%%%%%%%%%%%%%%%%%%%%%%%%%%%%%%%%%%%%%%%%%%%%%%%%%%%%%%%%%%%%%%%%%%%%%%%%%%%%%

\section{Introduction}
\emph{Degree-4 rigid-origami vertices} are the smallest spherical linkage mechanisms capable of rigid deformation~\cite{Belcastro2002} and are basic units of many deployable structures and origami metamaterials~\cite{Miura1970,Fang2016,He2025}.
The mechanism of each vertex can be generalized using four rigid sector panels~\cite{Wu2010,Walker2026}, and its folding motion, parameterized by the signed fold angles between adjacent panels, generally exhibits a rigid deformation with one degree-of-freedom~\cite{He2019}.
Exact fold-angle relations are known for general vertices including non-Euclidean vertices~\cite{Foschi2022,He2024,Zou2024,Hu2026}, and explicit representations have been obtained particularly for developable vertices (whose sector angles sum to $2\pi$)~\cite{Hu2023}.
However, to read the structure of the configuration space from the real roots of the fold-angle relations, it is necessary to check the realizability of the corresponding folded states, distinguish states related by reflection, detect spherical-quadrilateral self-intersection, and determine how the branches of these roots connect.
Moreover, the fold-angle relations show that the folding modes of rigid deformation can change as the sum of the sector angles varies~\cite{Waitukaitis2016,Waitukaitis2020}, but the roots do not always provide the same labels as the folding modes.
Also, the developed state of a developable vertex is a zero-energy folded state for a hinge model with zero natural fold angles~\cite{Lechenault2014,Brunck2016}, whereas a vertex made non-Euclidean by a small perturbation of the sector angles must become three-dimensional near the developed state because of geometric constraints.
Local minima of hinge energy in this neighborhood have been studied~\cite{Berry2020}, but it is unclear whether they coincide with folded states that locally minimize a nonplanarity measure defined solely by folding geometry.

Gram matrices have been used to describe polygonal-linkage moduli, with oriented configurations obtained by gluing two Gram regions along degenerate configurations~\cite{Khimshiashvili2011}.
For spherical quadrilaterals, the diagonal relation follows from a Gram determinant~\cite{Izmestiev2023}, while distances and signed volumes encode configurations up to orientation-preserving isometry~\cite{Waddle2026}.
Gram spectrahedra have also been used to describe prescribed-metric piecewise-affine immersions, including a degree-four flex example~\cite{Nelson2026}.

In this study, we provide a unified representation of degree-4 rigid-origami vertices using the oriented Gram configuration space.
Sec.~\ref{sec:OrientedGramConfig} defines this space from the crease-vector Gram matrix and signed minors.
Its points correspond bijectively to realizable folded states without relying on branch selection among the roots of the fold-angle relations.
Sec.~\ref{sec:Kinematics} derives folding kinematics from these configurations.
They recover signed fold angles and mountain--valley assignments and detect spherical-quadrilateral self-intersection;
the Gram-matrix rank distinguishes regular root mergers from nonregular planar states.
Sec.~\ref{sec:FoldingMode} classifies folding modes from the regular connected components of the space.
A criterion in the sector angles determines folding-mode connectivity even with self-intersection states included, without labeling real fold-angle roots.
Sec.~\ref{sec:PsudoDevelopedState} studies non-Euclidean perturbations of developable vertices.
An exact local constraint identifies pseudo-developed states and predicts the leading behavior of their nonplanarity measure from the reference developable vertex and the change in the sector-angle sum from $2\pi$;
the measure determines the leading-order energy landscape of equal-stiffness hinges with zero natural fold angles.

%%%%%%%%%%%%%%%%%%%%%%%%%%%%%%%%%%%%%%%%%%%%%%%%%%%%%%%%%%%%%%%%%%%%%%%%%%%%%%
%%%%%%%%%%%%%%%%%%%%%%%%%%%%%%%%%%%%%%%%%%%%%%%%%%%%%%%%%%%%%%%%%%%%%%%%%%%%%%
%%%%%%%%%%%%%%%%%%%%%%%%%%%%%%%%%%%%%%%%%%%%%%%%%%%%%%%%%%%%%%%%%%%%%%%%%%%%%%

\section{Oriented Gram configuration}\label{sec:OrientedGramConfig}
\begin{figure*}[t]
  \centering
  \includegraphics[width=\textwidth]{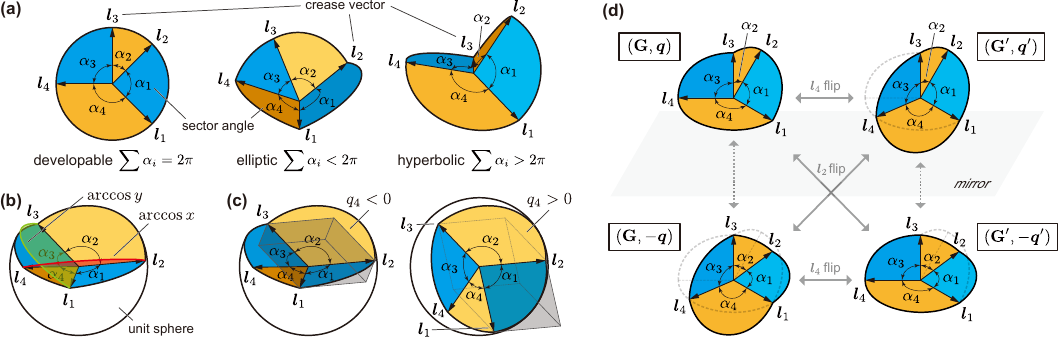}
  \caption{
    (a) Examples of degree-4 rigid-origami vertices. From left to right: a developable vertex with $\sum_i\alpha_i=2\pi$, an elliptic vertex with $\sum_i\alpha_i<2\pi$, and a hyperbolic vertex with $\sum_i\alpha_i>2\pi$.
    (b) The Gram coordinates $x,y$ correspond to the angles $\arccos x$ and $\arccos y$ formed by opposite crease vectors, respectively.
    (c) The component $q_4$ of $\bm{q}$ is the signed volume of the parallelepiped spanned by $\bm{l}_1$, $\bm{l}_2$, and $\bm{l}_3$.
    (d) Four folded states and their oriented Gram configurations compatible with fixed $\bm{l}_1$ and $\bm{l}_3$ for a developable vertex with $\bm{\alpha}=(\pi/2,\pi/4,\pi/2,3\pi/4)$. These form two Gram matrices $\bi{G}$ and $\bi{G}^\prime$, each with a pair of identifiers related by reflection, $\pm\bm{q}$ and $\pm\bm{q}^\prime$, respectively.
  }
  \label{fig:GramConfiguration}
\end{figure*}

Let the crease vectors $\bm{l}_i\in\RR^3,\ i \in \{1,2,3,4\}$ of a degree-4 rigid-origami vertex be unit vectors pointing outward from the vertex along the creases.
Let $\alpha_i\in(0,\pi)$ be the sector angle between $\bm{l}_i$ and $\bm{l}_{i+1}$ in cyclic order.
A Euclidean vertex whose four sector angles satisfy $\sum_i\alpha_i=2\pi$ is called a \emph{developable vertex}, and a non-Euclidean vertex for which $\sum_i\alpha_i\neq2\pi$ is called an \emph{elliptic vertex} if $\sum_i\alpha_i<2\pi$ and a \emph{hyperbolic vertex} if $\sum_i\alpha_i>2\pi$ [Fig.~\ref{fig:GramConfiguration}(a)].
Also, setting $c_i=\cos\alpha_i$, $s_i=\sin\alpha_i$, $x=\angles{\bm{l}_1}{\bm{l}_3}$, and $y=\angles{\bm{l}_2}{\bm{l}_4}$ [Fig.~\ref{fig:GramConfiguration}(b)], the Gram matrix $\bi{G}$ is given in terms of $\bi{L}\coloneqq[\bm{l}_1,\bm{l}_2,\bm{l}_3,\bm{l}_4]\in\RR^{3\times4}$ by
\begin{equation}
  \bi{G}(x,y)\coloneqq\bi{L}^\top\bi{L}=
  \begin{bmatrix}
    1&c_1&x&c_4\\
    c_1&1&c_2&y\\
    x&c_2&1&c_3\\
    c_4&y&c_3&1
  \end{bmatrix}.
\end{equation}

For a set of sector angles $\bm{\alpha}\coloneqq(\alpha_1,\alpha_2,\alpha_3,\alpha_4)^\top$, let the \emph{moduli space} of folded states be $\mathcal{M}(\bm{\alpha})\coloneqq\mathcal{L}(\bm{\alpha})/\mathrm{SO}(3)$, where $\mathcal{L}(\bm{\alpha})$ is the set of all $\bi{L}$ satisfying $\|\bm{l}_i\|=1$ and $\langle\bm{l}_i,\bm{l}_{i+1}\rangle=c_i$.
Here, the quotient space $\mathcal{L}(\bm{\alpha})/\mathrm{O}(3)$, which identifies rotations and reflections, corresponds bijectively to the following \emph{unoriented Gram configuration space} $\mathcal{C}(\bm{\alpha})$ using $\bi{G}(x,y)$:
\begin{equation}
  \mathcal{C}(\bm{\alpha})\coloneqq\left\{(x,y)\mid\det\bi{G}=0,\ |x|,|y|\le1,\ \forall i;\ \Delta_i\ge0\right\}.
  \label{eq:UnorientedGramConfig}
\end{equation}
Here, $\Delta_i$ is a principal minor, defined as the determinant of the matrix obtained by deleting row $i$ and column $i$ from $\bi{G}$;
for example, $\Delta_4=1+2c_1c_2x-c_1^2-c_2^2-x^2$.
Every folded state maps to a point of $\mathcal{C}(\bm{\alpha})$.
Indeed, $\det\bi{G}=0$ follows from $\rank\bi{G}=\rank\bi{L}\le3$, $\Delta_i\ge0$ follows from $\bi{G}\succeq0$, and $|x|,|y|\le1$ follows from $\|\bm{l}_i\|=1$.
Conversely, the conditions in Eq.~\eqref{eq:UnorientedGramConfig} make all principal minors of $\bi{G}(x,y)$ nonnegative (the adjacent minors are $s_i^2>0$, the opposite minors are $1-x^2\ge0$ and $1-y^2\ge0$, the principal minors are $\Delta_i\ge0$, and the full determinant is $\det\bi{G}=0$); thus, $\bi{G}\succeq0$ and $\rank\bi{G}\le3$, so $\bi{G}$ can be factored as $\bi{L}^\top\bi{L}$.
Because this factorization is unique up to a common $\mathrm{O}(3)$ transformation, $\mathcal{L}(\bm{\alpha})/\mathrm{O}(3)\simeq\mathcal{C}(\bm{\alpha})$ holds.
The algebraic equation $\det\bi{G}=0$ coincides with the diagonal relation of the spherical quadrilateral obtained by joining the endpoints of the crease vectors~\cite{Izmestiev2023,He2024}.
Hereafter, the pair $(x,y)$ is called Gram coordinates.

However, $\mathcal{C}(\bm{\alpha})$ cannot distinguish folded states related by reflection and is not isomorphic to $\mathcal{M}(\bm{\alpha})$.
We therefore introduce the following signed-minor vector as an identifier defined using the matrix $\bi{L}_{\hat{i}}$ obtained by deleting column $i$ from $\bi{L}$:
\begin{equation}
  \bm{q}\coloneqq(q_1,q_2,q_3,q_4)^\top,\quad q_i\coloneqq(-1)^{i+1}\det\bi{L}_{\hat{i}}.
\end{equation}
As shown in Fig.~\ref{fig:GramConfiguration}(c), $q_i$ is the signed volume of the parallelepiped spanned by the three crease vectors other than $i$.
From $\bi{L}\bm{q}=\bm{0}$, $\bi{G}=\bi{L}^\top\bi{L}$, and the Cauchy--Binet formula, $\bi{G}$ and $\bm{q}$ satisfy the following identities:
\begin{equation}
  \bi{G}\bm{q}=\bm{0},\quad\adj\bi{G}=\bm{q}\bm{q}^\top.
  \label{eq:AdjugateMatrix}
\end{equation}
For example, $q_4^2=\Delta_4=s_1^2s_2^2-(x-c_1c_2)^2\leq s_1^2s_2^2$, and similarly $|q_1|\leq s_2s_3$, $|q_2|\leq s_3s_4$, $|q_3|\leq s_1s_4$, and $|q_4|\leq s_1s_2$.
Also, under $\bi{L}\mapsto\bi{Q}\bi{L}$ with $\bi{Q}\in\mathrm{O}(3)$, $\bi{G}\mapsto\bi{G}$, whereas $\bm{q}\mapsto(\det\bi{Q})\bm{q}=\pm\bm{q}$.
Therefore, when $\rank\bi{G}=3$, $\pm\bm{q}$ uniquely distinguish configurations related by reflection that correspond to the same $\bi{G}$ [Fig.~\ref{fig:GramConfiguration}(d)].
On the other hand, when $\rank\bi{G}\le2$, $\bm{q}=\bm{0}$, and the $\mathrm{O}(3)$ orbit and the $\mathrm{SO}(3)$ orbit coincide.
Thus, the following \emph{oriented Gram configuration space} $\mathcal{G}(\bm{\alpha})$ is isomorphic to $\mathcal{M}(\bm{\alpha})$; that is, $\mathcal{M}(\bm{\alpha})\coloneqq\mathcal{L}(\bm{\alpha})/\mathrm{SO}(3)\simeq\mathcal{G}(\bm{\alpha})$:
\begin{equation}
  \mathcal{G}(\bm{\alpha})\coloneqq\left\{(\bi{G},\bm{q})\mid(x,y)\in\mathcal{C}(\bm{\alpha}),\ \adj\bi{G}=\bm{q}\bm{q}^\top\right\}.
  \label{eq:OrientedGramConfig}
\end{equation}

%%%%%%%%%%%%%%%%%%%%%%%%%%%%%%%%%%%%%%%%%%%%%%%%%%%%%%%%%%%%%%%%%%%%%%%%%%%%%%
%%%%%%%%%%%%%%%%%%%%%%%%%%%%%%%%%%%%%%%%%%%%%%%%%%%%%%%%%%%%%%%%%%%%%%%%%%%%%%
%%%%%%%%%%%%%%%%%%%%%%%%%%%%%%%%%%%%%%%%%%%%%%%%%%%%%%%%%%%%%%%%%%%%%%%%%%%%%%

\section{Kinematics}\label{sec:Kinematics}
\begin{figure*}[t]
  \centering
  \includegraphics[width=\textwidth]{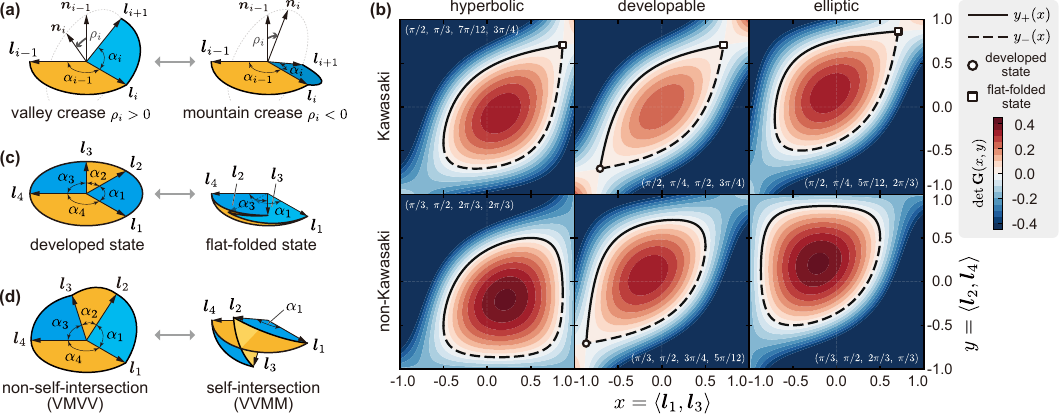}
  \caption{%
    (a) Sign convention for the oriented fold angle $\rho_i$: $\rho_i>0$ and $\rho_i<0$ denote valley and mountain folds, respectively.
    (b) Contours of $\det\bi{G}(x,y)$ and unoriented Gram configuration spaces $\mathcal{C}(\bm{\alpha})$ for several vertices. The upper and lower rows show vertices satisfying and not satisfying Kawasaki's condition, respectively; the columns show hyperbolic, developable, and elliptic vertices from left to right. The sector angles $\bm{\alpha}$ are shown in the plot. Solid and dashed black lines show the portions of the real solution branches \(y_+(x)\) and \(y_-(x)\) of \(\det\bi{G}(x,y)=0\) that lie in \(\mathcal{C}(\bm{\alpha})\), while the open circles and squares mark nonregular points corresponding to the developed and flat-folded states, respectively.
    (c) Examples of developed and flat-folded states.
    (d) Examples of the presence or absence of self-intersection at a developable vertex $\bm{\alpha}=(\pi/3,\pi/2,3\pi/4,5\pi/12)$.
  }
  \label{fig:GramKinematics}
\end{figure*}

The configuration $(\bi{G},\bm{q})$ reconstructs all fold angles in the corresponding folded state.
Let the fold angles be $\rho_i:=\operatorname{atan2}(\langle\bm{l}_i,\bm{n}_{i-1}\times\bm{n}_i\rangle,\langle\bm{n}_{i-1},\bm{n}_i\rangle)$ for the panel unit normal $\bm{n}_i:=(\bm{l}_i\times\bm{l}_{i+1})/s_i$ [Fig.~\ref{fig:GramKinematics}(a)].
If $\rho_i>0$ denotes a valley fold and $\rho_i<0$ denotes a mountain fold, the following holds for $i$ in cyclic order:
\begin{equation}
  \cos\rho_i = \frac{c_{i-1}c_i-\langle\bm{l}_{i-1},\bm{l}_{i+1}\rangle}{s_{i-1}s_i},\ 
  \sin\rho_i = \frac{(-1)^{i+1}q_{i+2}}{s_{i-1}s_i}.
  \label{eq:FoldReconstruction}
\end{equation}
The fold angles reconstructed from $(\bi{G},\bm{q})$ satisfy the opposite and adjacent relations~\cite{Foschi2022};
the former is illustrated by the relation between $\rho_1$ and $\rho_3$ as $y=c_1c_4-s_1s_4\cos\rho_1=c_2c_3-s_2s_3\cos\rho_3$, obtained from Eq.~\eqref{eq:FoldReconstruction}:
the latter is illustrated by the relation between $\rho_1$ and $\rho_2$, obtained by substituting $x=c_1c_2-s_1s_2\cos\rho_2$, $y=c_1c_4-s_1s_4\cos\rho_1$, and $q_3q_4=-s_1^2s_2s_4\sin\rho_1\sin\rho_2$ from Eq.~\eqref{eq:FoldReconstruction} into $q_3q_4=c_2y+c_4x-c_1xy-s_1^2c_3-c_1c_2c_4$ from Eq.~\eqref{eq:AdjugateMatrix}.
Consequently, Eqs.~\eqref{eq:OrientedGramConfig} and~\eqref{eq:FoldReconstruction} describe a \emph{folding motion}, which is a continuous path of $\mathcal{M}(\bm{\alpha})\simeq\mathcal{G}(\bm{\alpha})$.
Hereafter, the folded state, the element of $\mathcal{M}(\bm{\alpha})$, is represented by $\bm{\rho}=(\rho_1,\rho_2,\rho_3,\rho_4)^\top$.

If $\rank\bi{G}=3$ exists, $\mathcal{G}(\bm{\alpha})$ is a one-dimensional semialgebraic curve, regular at its rank-three points.
Since Eq.~\eqref{eq:UnorientedGramConfig} defines $\mathcal{C}(\bm{\alpha})$ as a semialgebraic subset of the zero set of the nonzero polynomial $\det\bi{G}$, it follows that $\dim\mathcal{C}(\bm{\alpha})\leq1$.
For $|x|<1$, $\mathcal{C}(\bm{\alpha})$ consists of the real points $(x,y_\pm(x))$ satisfying the inequalities in Eq.~\eqref{eq:UnorientedGramConfig} [Fig.~\ref{fig:GramKinematics}(b)]:
\begin{equation}
  y_\pm(x)=\frac{c_1c_4+c_2c_3-x(c_1c_3+c_2c_4)\pm\sqrt{\Delta_2(x)\Delta_4(x)}}{1-x^2}.
\end{equation}
The branches satisfy $q_2q_4=\mp\sqrt{\Delta_2\Delta_4}$ by Eq.~\eqref{eq:AdjugateMatrix}.
At a rank-three point, Jacobi's formula gives $\nabla_{(x,y)}\det\bi{G}=2(q_1q_3,q_2q_4)\ne\bm{0}$;
otherwise, $\bm{q}\ne\bm{0}$ would have at most two adjacent nonzero components, contradicting $\bi{L}\bm{q}=\bm{0}$ and the independence of adjacent crease vectors.
Since $\bi{G}\succeq0$ persists along $\det\bi{G}=0$ near a rank-three point, $\mathcal{C}(\bm{\alpha})$ is locally a regular curve.
Eq.~\eqref{eq:AdjugateMatrix} corresponds each $(x,y)\in\mathcal{C}(\bm{\alpha})$ to either $\bm{q}=\bm{0}$ or a pair $\pm\bm{q}$;
at rank three, fixing the sign of any $q_i\neq0$ reconstructs $\bm{q}$ smoothly.

When $\dim\mathcal{G}(\bm{\alpha})\leq1$, a \emph{planar state}, in which all crease vectors lie in the same plane, corresponds to a nonregular point of $\mathcal{G}(\bm{\alpha})$ and satisfies $\bm{q}=\bm{0}$.
Indeed, taking any planar state $\rho_i\in\{0,\pm\pi\}$ as the reference and fixing linearly independent $\bm{l}_1,\bm{l}_2$, folded states near that state can be represented by increments $\theta,\phi$ that rotate $\bm{l}_3,\bm{l}_4$ about the $\bm{l}_2,\bm{l}_1$ axes, respectively.
The necessary and sufficient condition for preserving the four sector angles is $h(\theta,\phi):=\langle\bm{l}_3(\theta),\bm{l}_4(\phi)\rangle-c_3=0$.
Since $\partial h(0,0)/\partial\theta=\partial h(0,0)/\partial\phi=0$ and $|\det\bi{H}_h(0,0)|=\prod_i s_i>0$ for the Hessian $\bi{H}_h$ of $h$, the Morse lemma implies that $h=0$ consists of two crossing curves or an isolated point at the planar state $(\theta,\phi)=(0,0)$.
Also, the definition of $q_i$ gives $|\partial q_4/\partial\theta|=s_1s_2>0$, $|\partial q_3/\partial\phi|=s_1s_4>0$, and $\partial q_4/\partial\phi=\partial q_3/\partial\theta=0$; therefore, the map $(\theta,\phi)\mapsto(q_4,q_3)$ has a nonzero Jacobian determinant and is locally invertible.
Thus, $\mathcal{G}(\bm{\alpha})$ near the point $(\bi{G},\bm{q})=(\bi{G}',\bm{0})$ with $\rank\bi{G}'=2$, corresponding to the planar state, has the same form as $h=0$ near $(\theta,\phi)=(0,0)$.
Consequently, only planar states corresponding to the rank-two part are nonregular points of the curve traced by $\mathcal{G}(\bm{\alpha})$.

Among the planar state, the case $\bm{\rho}=\bm{0}$ is referred to as the \emph{developed state}, while all other cases are termed \emph{flat-folded states} [Fig.~\ref{fig:GramKinematics}(c)].
Whereas the developed state can only occur at developable vertices satisfying $\alpha_1 + \alpha_2 + \alpha_3 + \alpha_4 = 2\pi$, flat-folded states can also arise at non-developable (non-Euclidean) vertices.
In particular, for vertices that satisfy the Kawasaki condition $\alpha_1 - \alpha_2 + \alpha_3 - \alpha_4 = 0$, there exist flat-folded states for which $\bm{\rho} \in \{\pm\pi\}^4$~\cite{Hull1994,Zimmermann2020};
for these, the Gram coordinate is $(x,y)=(\cos(\alpha_1-\alpha_2),\cos(\alpha_2-\alpha_3))$; when the vertex is also developable, these coordinates differ from those of its developed state, $(\cos(\alpha_1+\alpha_2),\cos(\alpha_2+\alpha_3))$.

Moreover, the signs of the components of $\bm{q}$ give a condition for self-intersection of the spherical quadrilateral.
For a folded state satisfying $\rho_i\notin\{0,\pm\pi\}$ for all $i$, as shown in Fig.~\ref{fig:GramKinematics}(d), the spherical quadrilateral self-intersects if and only if its mountain--valley (MV) assignment is MMVV up to cyclic permutation~\cite{He2024}.
Using Eq.~\eqref{eq:FoldReconstruction}, this condition is equivalent to the following:
\begin{equation}
  q_1q_3<0\quad\text{and}\quad q_2q_4<0.
  \label{eq:SelfIntersection}
\end{equation}

%%%%%%%%%%%%%%%%%%%%%%%%%%%%%%%%%%%%%%%%%%%%%%%%%%%%%%%%%%%%%%%%%%%%%%%%%%%%%%
%%%%%%%%%%%%%%%%%%%%%%%%%%%%%%%%%%%%%%%%%%%%%%%%%%%%%%%%%%%%%%%%%%%%%%%%%%%%%%
%%%%%%%%%%%%%%%%%%%%%%%%%%%%%%%%%%%%%%%%%%%%%%%%%%%%%%%%%%%%%%%%%%%%%%%%%%%%%%

\section{Folding modes}\label{sec:FoldingMode}
The real roots $y_+(x)$ and $y_-(x)$ describe $\mathcal{C}(\bm{\alpha})$, which does not necessarily correspond to a \emph{folding mode}, a smooth embedded submanifold of $\mathcal{M}(\bm{\alpha})$.
In other words, these roots do not always uniquely label each regular connected component of $\mathcal{G}(\bm{\alpha})\simeq\mathcal{M}(\bm{\alpha})$, which traces a one-dimensional curve, including self-intersection folded states.
Therefore, we clarify the folding modes directly from the sector angles.

For arbitrary sector angles $\bm{\alpha}$, the \emph{angular defect} $K:=2\pi-\sum_i\alpha_i$ is equivalent to the discrete Gaussian curvature at the vertex~\cite{Huffman1976} and is positive, zero, and negative for elliptic, developable, and hyperbolic vertices, respectively.
Also, for $p_{12}:=\cos(\alpha_1+\alpha_2)$, $p_{34}:=\cos(\alpha_3+\alpha_4)$, $m_{12}:=\cos(\alpha_1-\alpha_2)$, and $m_{34}:=\cos(\alpha_3-\alpha_4)$, assume $m_{34}\ne m_{12}$ and take $m_{12}>m_{34}$ without loss of generality.
Although $0<\alpha_i<\pi$ implies $|K|<2\pi$, the existence of a nonplanar folded state imposes a stronger condition~\cite{He2024}.
The diagonal entries of Eq.~\eqref{eq:AdjugateMatrix} give $q_2^2=(x-p_{34})(m_{34}-x)$ and $q_4^2=(x-p_{12})(m_{12}-x)$; since $m_{12}>m_{34}$, their nonnegativity confines $x$ to $[\max(p_{12},p_{34}),m_{34}]$.
For a nonplanar folded state this interval must have positive length, requiring $\max(p_{12},p_{34})<m_{34}$, equivalently
\begin{equation}
  \begin{aligned}
    |c_1c_2-c_3c_4|&<s_1s_2+s_3s_4\\
    &\Longleftrightarrow
    -2\min_i\alpha_i<K<2\pi-2\max_i\alpha_i.
  \end{aligned}
  \label{eq:ExistenceCondition}
\end{equation}
We exclude $p_{12}=p_{34}=-1$ here:
its admissible interval includes $x=-1$, where $\bm{l}_1$ and $\bm{l}_3$ are antiparallel and $(q_2,q_4)$ does not distinguish all configurations.

For the remaining cases, $|x|<1$ throughout the admissible interval;
thus, to examine the regular connected components of $\mathcal{G}(\bm{\alpha})$, we focus on the signs of $q_2,q_4$.
Upon fixing $\bm{l}_1,\bm{l}_3$, the positions of $\bm{l}_2,\bm{l}_4$ are uniquely determined by the known inner products and the signs of $q_2,q_4$.
In particular, under $\gamma:=c_1c_2-c_3c_4\ne0$, Eq.~\eqref{eq:AdjugateMatrix} also recovers $x$ from $w:=q_4^2-q_2^2$; therefore, $\mathcal{G}(\bm{\alpha})$ can be represented by $(q_2,q_4)$ alone.
Here, combining the diagonal components of Eq.~\eqref{eq:AdjugateMatrix} shows that both $q_2^2$ and $q_4^2$ are quadratic functions of $x$.
For each $x$ in the open admissible interval under Eq.~\eqref{eq:ExistenceCondition}, $q_2,q_4\ne0$; therefore, the four sign combinations of $q_2,q_4$ each form one arc.
Although the projection $(\bi{G},\bm{q})\mapsto(q_2,q_4)$ is not injective for $\gamma=0\Longleftrightarrow c_1c_2=c_3c_4$, reconstruction of $\mathcal{G}(\bm{\alpha})$ from $x$ and the sign combination of $q_2,q_4$ remains valid and does not affect the following classification.
Denote the arcs by $C_+$ if $q_2,q_4>0$, $C_\mp$ if $q_2<0<q_4$, $C_\pm$ if $q_4<0<q_2$, and $C_-$ if $q_2,q_4<0$.

\begin{figure*}[t]
  \centering
  \includegraphics[width=\textwidth]{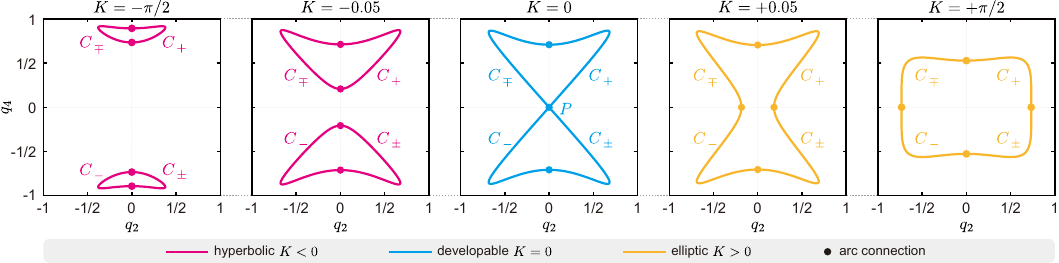}
  \caption{%
    Projection of the oriented Gram configuration space onto $(q_2,q_4)$ under the uniform perturbation $\alpha_i:=\bar{\alpha}_i-K/4$ of the developable vertex $\bar{\bm{\alpha}}=(\pi/3,\pi/2,3\pi/4,5\pi/12)$.
    The plotting range on both axes is $[-1,1]$, since $|q_2|<1$ and $|q_4|<1$.
    Magenta, cyan, and yellow curves correspond to hyperbolic ($K<0$), developable ($K=0$), and elliptic ($K>0$) vertices, respectively.
    Filled circles mark connection points of the four arcs $C_+,C_\mp,C_\pm,C_-$, including the planar state $P$ at $K=0$.
  }
  \label{fig:GlobalModes}
\end{figure*}

At the endpoints of the closure of each arc, $q_2q_4=0$; therefore, which component of $(q_2,q_4)$ vanishes reveals the connections between arcs and hence the folding modes.
At an endpoint where only one of $q_2,q_4$ vanishes, the corresponding $x$ is a simple root; therefore, $x$ and $\mathcal{G}(\bm{\alpha})$ depend smoothly on that $q_2$ or $q_4$, and the two arcs corresponding to its positive and negative signs connect smoothly.
Since $m_{34}<m_{12}$, $q_2=0$ always at the upper endpoint $x=m_{34}$, whereas the component $q_2$ or $q_4$ vanishing at the lower endpoint $x=\max(p_{12},p_{34})$ changes according to the order of $p_{12},p_{34}$; therefore, we distinguish cases by their order.
If $p_{12}=p_{34}=:p>-1$, then $(q_2,q_4)=(0,0)$ at the lower endpoint $x=\max(p_{12},p_{34})$, and the four arcs $C_+,C_\mp,C_\pm,C_-$ meet at a point $P$ corresponding to a planar state.
At the upper endpoint $x=m_{34}$, by contrast, two points satisfying $(q_2,q_4)=(0,\pm\sqrt{(m_{12}-m_{34})(m_{34}-p)})$ exist; $C_+$ and $C_\mp$ connect at $q_4>0$, and $C_\pm$ and $C_-$ connect at $q_4<0$.
Consequently, $\mathcal{G}(\bm{\alpha})\setminus\{P\}$ has two folding modes whose closures meet at $P$.
Even if $p_{12}\ne p_{34}$, at the upper endpoint $x=m_{34}$ there exist $(q_2,q_4)=(0,\pm\sqrt{(m_{12}-m_{34})(m_{34}-p_{12})})$; thus $C_+$ and $C_\mp$ connect at $q_4>0$, and $C_\pm$ and $C_-$ connect at $q_4<0$.
At the lower endpoint $x=\max(p_{12},p_{34})$, by contrast, if $p_{12}<p_{34}$, then $(q_2,q_4)=(0,\pm\sqrt{(m_{12}-p_{34})(p_{34}-p_{12})})$; therefore, $C_+$ and $C_\mp$ connect, and $C_\pm$ and $C_-$ connect, without changing the sign of $q_4$.
Conversely, if $p_{12}>p_{34}$, then $(q_2,q_4)=(\pm\sqrt{(m_{34}-p_{12})(p_{12}-p_{34})},0)$, and $C_+$ and $C_\pm$ connect smoothly there, as do $C_\mp$ and $C_-$.
Consequently, $\mathcal{G}(\bm{\alpha})$ consists of two disjoint folding modes for $p_{12}<p_{34}$, but of one connected folding mode for $p_{12}>p_{34}$.
The classification of folding modes is therefore expressed as follows:
\begin{equation}
  \begin{aligned}
    p_{12}<p_{34}:\ &C_+\leftrightarrow C_\mp,\quad C_-\leftrightarrow C_\pm,\\
    p_{12}=p_{34}:\ &P\leftrightarrow C_+\leftrightarrow C_\mp,\quad P\leftrightarrow C_\pm\leftrightarrow C_-,\\
    p_{12}>p_{34}:\ &C_+\leftrightarrow C_\mp\leftrightarrow C_-\leftrightarrow C_\pm.
  \end{aligned}
  \label{eq:GlobalQTopologyNearKZero}
\end{equation}
For the developable reference vertex $\bar{\bm{\alpha}}=(\pi/3,\pi/2,3\pi/4,5\pi/12)$, the uniform perturbation $\alpha_i:=\bar{\alpha}_i-K/4$ gives $p_{12}-p_{34}=\sin(K/2)$;
thus, the three cases in Eq.~\eqref{eq:GlobalQTopologyNearKZero} correspond to $K<0$, $K=0$, and $K>0$, respectively [Fig.~\ref{fig:GlobalModes}].
Note that $\max(p_{12},p_{34})=m_{34}$ is the boundary for the existence of nonplanar folded states, whereas $p_{12}=p_{34}$ or $m_{12}=m_{34}$ in the interior satisfying $\max(p_{12},p_{34})<m_{34}$ is a boundary for the connection of folding modes.

The connectivity of folding modes obtained above is preserved under complementary-angle duality~\cite{Hull2025}.
Set $\alpha_i^*=\pi-\alpha_i$; the corresponding angular defect is $K^*=-K$, and using $\bi{D}=\operatorname{diag}(1,-1,1,-1)$, the Gram matrix and identifier are expressed as $\bi{G}^*=\bi{D}\bi{G}\bi{D}$ and $\bm{q}^*=\bi{D}\bm{q}$, respectively.
This orthogonal transformation preserves positive semidefiniteness and rank of the Gram matrix and does not change $p_{12},p_{34},m_{12},m_{34}$ or $(x,y)$, while it reverses both signs of $q_2,q_4$ and interchanges $C_+$ with $C_-$ and $C_\mp$ with $C_\pm$.
Hence, the connection type of the folding modes classified above is invariant, and when there are two folding modes, their sign labels are exchanged.

%%%%%%%%%%%%%%%%%%%%%%%%%%%%%%%%%%%%%%%%%%%%%%%%%%%%%%%%%%%%%%%%%%%%%%%%%%%%%%
%%%%%%%%%%%%%%%%%%%%%%%%%%%%%%%%%%%%%%%%%%%%%%%%%%%%%%%%%%%%%%%%%%%%%%%%%%%%%%
%%%%%%%%%%%%%%%%%%%%%%%%%%%%%%%%%%%%%%%%%%%%%%%%%%%%%%%%%%%%%%%%%%%%%%%%%%%%%%

\section{Pseudo-developed state}\label{sec:PsudoDevelopedState}
In light of the connectivity of folding modes, we consider folded states of non-Euclidean vertices that approach the developed state of a reference developable vertex as $K\to0$.
Among these states, we identify pseudo-developed states by locally minimizing a geometric nonplanarity measure.

For a developable vertex $\bar{\bm{\alpha}}:=(\bar\alpha_1,\bar\alpha_2,\bar\alpha_3,\bar\alpha_4)^\top$, $\sum_i\bar\alpha_i=2\pi$, introduce an arbitrary smooth perturbation family $\bm{\alpha}(K)$ satisfying $\bm{\alpha}(0)=\bar{\bm{\alpha}}$ and $\sum_i\alpha_i(K)=2\pi-K$.
Also set $\bm{p}:=(q_3,q_4)^\top$.
Since Eq.~\eqref{eq:AdjugateMatrix} uniquely determines $q_1,q_2$ from $\bm{p}$ and $(x,y)$, the pair $(\bm{p},K)$ is $(\bm{0},0)$ at the developed state.
In its neighborhood $(\bm{p},K)\to(\bm{0},0)$, the family $\mathcal{G}[\bm{\alpha}(K)]$ is isomorphic to the local constraint $H(\bm{p};K)=0$ in $\bm{p}$ and $K$.
Substitute the Gram coordinates $(x(\bm{p},K),y(\bm{p},K))=(c_1c_2-\sqrt{s_1^2s_2^2-q_4^2},c_1c_4-\sqrt{s_1^2s_4^2-q_3^2})$, reconstructed from Eq.~\eqref{eq:AdjugateMatrix} so as to connect to the developed-state Gram coordinates $(\bar c_1\bar c_2-\bar s_1\bar s_2,\bar c_1\bar c_4-\bar s_1\bar s_4)$, into the $[3,4]$ component of Eq.~\eqref{eq:AdjugateMatrix}:
\begin{equation}
  H(\bm{p};K):=s_1^2(c_4x-c_3)-(c_1x-c_2)(y-c_1c_4)-q_3q_4=0.
  \label{eq:localconstraint}
\end{equation}
Conversely, Eq.~\eqref{eq:AdjugateMatrix} and $H=0$ determine $\bi{G}\succeq0$ and $\rank\bi{G}\le3$ since $s_1^2>0$, and $q_1,q_2$ are recovered from $\bi{G}\bm{q}=\bm{0}$; hence Eq.~\eqref{eq:localconstraint} exhausts $\mathcal{G}[\bm{\alpha}(K)]$ as $(\bm{p},K)\to(\bm{0},0)$.
Define a \emph{pseudo-developed state} as a folded state corresponding to a configuration that minimizes the nonplanarity measure $\Phi(\bm{q}):=\|\bm{q}\|^2=\operatorname{tr}(\adj\bi{G})=\sum_{i=1}^4q_i^2$, which vanishes at planar states, on $H(\bm{p};K)=0$ in a local neighborhood at fixed $K\neq0$.
Denote the two reflection-related local-minimum identifiers by $\tilde{\bm{q}}_{\min}^{\pm}(K)$, where $\tilde{\bm{q}}_{\min}^{-}(K)=-\tilde{\bm{q}}_{\min}^{+}(K)$.
Their common nonplanarity measure is $\tilde\Phi_{\min}(K):=\Phi[\tilde{\bm{q}}_{\min}^{\pm}(K)]$.
\begin{figure*}[t]
  \centering
  \includegraphics[width=\textwidth]{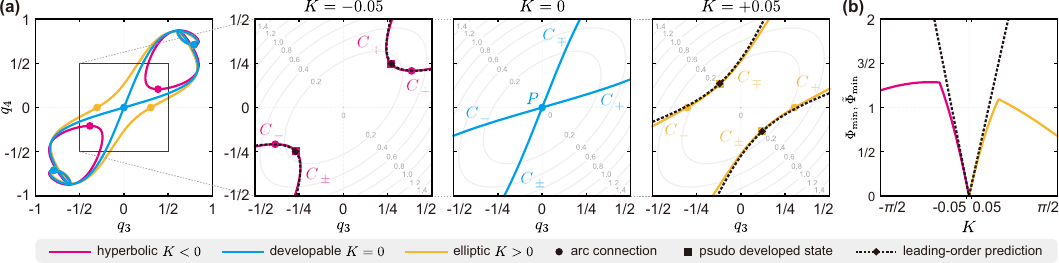}
  \caption{
    (a) Projection of the oriented Gram configuration space onto $(q_3,q_4)$ for the uniform perturbation $\alpha_i:=\bar\alpha_i-K/4$ of the developable vertex $\bar{\bm{\alpha}}=(\pi/3,\pi/2,3\pi/4,5\pi/12)$.
    The left panel shows $K=-0.05,0,+0.05$ over $[-1,1]^2$; its box marks $[-1/2,1/2]^2$, enlarged in the three panels to the right.
    As in Fig.~\ref{fig:GlobalModes}, magenta, cyan, and yellow curves correspond to $K<0$, $K=0$, and $K>0$, respectively, and filled circles mark connections of the four arcs.
    In the enlarged panels, squares mark pseudo-developed states, the local minimizers of $\Phi$ for $K\ne0$.
    The gray solid curves show contours of $\Phi$ at intervals of $0.2$, and the black dashed curves show the leading term of the local constraint $\bm{p}^\top\bi{M}\bm{p}=\bar s_1^2\bar s_3K$.
    (b) Global minimum nonplanarity measure for angular defect $K\in[-\pi/2,\pi/2]$.
    The magenta and yellow curves are the global minimum nonplanarity measure $\Phi_{\min}(K)$ for $K<0$ and $K>0$, respectively, which are obtained by numerically minimizing $\Phi$ over the entire oriented Gram configuration space.
    The black dashed curves show the leading term $\bar s_1^2\bar s_3K/\lambda_{\sgn(K)}$ of the local minimum nonplanarity measure $\tilde\Phi_{\min}(K)$ for $K>0$ and $K<0$ and give the one-sided tangents to the solid curve at $K=0$.
  }
  \label{fig:PseudoDevelopedState}
\end{figure*}

The exact $\tilde{\bm{q}}_{\min}^{\pm}(K)$ and $\tilde\Phi_{\min}(K)$ are obtained by directly minimizing $\Phi[\bm{q}(\bm{p};K)]$ along the curve in Eq.~\eqref{eq:localconstraint}, where $\bm{q}(\bm{p};K)$ is reconstructed from Eq.~\eqref{eq:AdjugateMatrix}.
Direct minimization alone, however, does not make the leading coefficients selected as $K\to0$ clear, so we derive their asymptotic expressions below.
Linearizing $\bm{q}$ solved from Eq.~\eqref{eq:AdjugateMatrix} around the developed state $(\bm{p},K)=(\bm{0},0)$ gives $\bm{q}=\bi{B}\bm{p}+O(|K|\|\bm{p}\|+\|\bm{p}\|^3)$, $\bi{B}:=D_{\bm{p}}\bm{q}(\bm{0};0)$; hence $\Phi(\bm{q})=\bm{p}^\top\bi{W}\bm{p}+O(|K|\|\bm{p}\|^2+\|\bm{p}\|^4)$, $\bi{W}:=\bi{B}^\top\bi{B}\succ0$.
Taylor expansion of the local constraint in Eq.~\eqref{eq:localconstraint} at $(\bm{p},K)=(\bm{0},0)$ gives its leading terms as
\begin{equation}
  \begin{gathered}
    \bm{p}^\top\bi{M}\bm{p}=\bar s_1^2\bar s_3K+O(K^2+|K|\|\bm{p}\|^2+\|\bm{p}\|^4),\\
    \bi{M}=-\frac{1}{2\bar s_2\bar s_4}\begin{bmatrix}
      \bar s_2\sin(\bar\alpha_3+\bar\alpha_4)&\bar s_2\bar s_4\\
      \bar s_2\bar s_4&\bar s_4\sin(\bar\alpha_2+\bar\alpha_3)
    \end{bmatrix}.
  \end{gathered}
  \label{eq:NearNormal}
\end{equation}
Since $\det\bi{M}=-\bar s_1\bar s_3/(4\bar s_2\bar s_4)<0$, $\bi{M}$ is indefinite.
Let $\lambda_-<0<\lambda_+$ and $\bm{v}_-,\bm{v}_+$ be generalized eigenvalues and eigenvectors satisfying $\bi{M}\bm{v}_\pm=\lambda_\pm\bi{W}\bm{v}_\pm$ and $\bm{v}_\pm^\top\bi{W}\bm{v}_\pm=1$.
Because the leading terms of $\Phi(\bm{q})$ and $H=0$ are both quadratic forms, $\Phi$ is minimized in the positive eigenvector direction $\bm{v}_+$ for $K>0$ and in the negative direction $\bm{v}_-$ for $K<0$.
Rescaling $\bm{p}=\sqrt{|K|}\bm{u}$ with a suitable vector $\bm{u}$, $H/|K|$ and $\Phi/|K|$ converge to $\bm{u}^\top\bi{M}\bm{u}-\bar s_1^2\bar s_3\sgn(K)$ and $\bm{u}^\top\bi{W}\bm{u}$, respectively.
The two nondegenerate minima of this limiting problem persist for sufficiently small $|K|$.
Therefore, the exact $\tilde{\bm{q}}_{\min}^{\pm}(K)$ corresponding to pseudo-developed states satisfy the following asymptotic expressions, and the leading coefficient of their common nonplanarity measure $\tilde\Phi_{\min}(K)$ is determined only by the reference developable vertex $\bar{\bm{\alpha}}$:
\begin{equation}
  \begin{gathered}
    \tilde{\bm{q}}_{\min}^{\pm}(K)=\pm\sqrt{\frac{\bar s_1^2\bar s_3K}{\lambda_{\sgn(K)}}}\,\bi{B}\bm{v}_{\sgn(K)}+o(\sqrt{|K|}),\\
    \tilde\Phi_{\min}(K)=\frac{\bar s_1^2\bar s_3K}{\lambda_{\sgn(K)}}+o(|K|).
  \end{gathered}
  \label{eq:NearQState}
\end{equation}
Fig.~\ref{fig:PseudoDevelopedState}(a) shows the full-range and local $(q_3,q_4)$ projections with the pseudo-developed states, while Fig.~\ref{fig:PseudoDevelopedState}(b) compares the global minimum nonplanarity measure $\Phi_{\min}(K):=\min\Phi(\bm{q})$ with the local asymptotic prediction.
Even when $\Phi[\bm{q}(\bm{p};K)]$ is minimized exactly, a minimum on the regular part of the local constraint in Eq.~\eqref{eq:localconstraint} at $K\neq0$ satisfies $\nabla_{\bm{p}}\Phi[\bm{q}(\bm{p};K)]=\mu\nabla_{\bm{p}}H(\bm{p};K)$, $\mu\in\RR$, and its leading term agrees with the generalized eigenvalue problem above; higher-order corrections depend on the chosen perturbation family $\bm{\alpha}(K)$.

Near the developed state, where $|\rho_i|<\pi/2$, the leading directions $\bm{v}_\pm$ also minimize, to leading order, the equal-stiffness hinge energy $U=(k/2)\sum_i\rho_i^2=(k/2)\sum_i\arcsin^2(q_{i+2}/(s_{i-1}s_i))$ for a panel-hinge model with zero natural fold angles and $k>0$~\cite{Lechenault2014,Brunck2016}.
Here, $s_i=\bar s_i+O(K)$ and $\bm{q}=\bi{B}\bm{p}+O(|K|\|\bm{p}\|+\|\bm{p}\|^3)$, so $U$ can be approximated by $U\simeq(k/2)(\bi{B}\bm{p})^\top\bi{S}(\bi{B}\bm{p})$, where $\bi{S}=\diag((\bar s_2\bar s_3)^{-2},(\bar s_3\bar s_4)^{-2},(\bar s_4\bar s_1)^{-2},(\bar s_1\bar s_2)^{-2})$.
Using $\sin(\bar\alpha_1+\bar\alpha_2)\sin(\bar\alpha_2+\bar\alpha_3)=\bar s_1\bar s_3-\bar s_2\bar s_4$, the coefficient matrix of $U$ satisfies $\bi{B}^\top\bi{S}\bi{B}=\eta\bi{W}+\xi\bi{M}$, $\eta=1/(\bar s_1\bar s_2\bar s_3\bar s_4)>0$, $\xi\in\RR$.
On the leading constraint in Eq.~\eqref{eq:NearNormal}, the contribution of $\bi{M}$ is constant, $\bm{p}^\top\bi{M}\bm{p}=\bar s_1^2\bar s_3K$, so $U$ and $\Phi$ select the same direction to leading order.
The minima of $U$ and $\Phi[\bm{q}(\bm{p};K)]$ including higher-order terms generally do not coincide.

%%%%%%%%%%%%%%%%%%%%%%%%%%%%%%%%%%%%%%%%%%%%%%%%%%%%%%%%%%%%%%%%%%%%%%%%%%%%%%
%%%%%%%%%%%%%%%%%%%%%%%%%%%%%%%%%%%%%%%%%%%%%%%%%%%%%%%%%%%%%%%%%%%%%%%%%%%%%%
%%%%%%%%%%%%%%%%%%%%%%%%%%%%%%%%%%%%%%%%%%%%%%%%%%%%%%%%%%%%%%%%%%%%%%%%%%%%%%

\section{Discussion}\label{sec:discussion}
The present analysis is restricted to a single degree-4 vertex whose sector angles satisfy $\alpha_i\in(0,\pi)$.
Extending this formulation to origami containing multiple degree-4 vertices and quadrilateral panels requires intervertex compatibility conditions, such as agreement of the fold angles assigned by the vertices at both ends of a shared crease~\cite{He2020,Imada2025}.
For the expansion to degree-5 or higher vertices, $\adj\bi{G}=\bm{0}$ since $\rank\bi{G}\le3$, so the representation using Gram coordinates and the signed-minor vector considered here cannot be applied directly; reduction by symmetry is separately required~\cite{Grasinger2024}.
Also, the connectivity classification in Eq.~\eqref{eq:GlobalQTopologyNearKZero} excludes $m_{12}=m_{34}$ and $p_{12}=p_{34}=-1$, so connectivity for more general $\alpha_i$ requires separate investigation.

For folded states with $\rho_i\notin\{0,\pm\pi\}$ for all $i$, Eq.~\eqref{eq:SelfIntersection} detects self-intersection of the spherical quadrilateral but does not account for panel contacts~\cite{Fang2016self,He2022}.
The folding-mode classification is also based on the connectivity of $\mathcal{G}(\bm{\alpha})$, including self-intersection, so the connectivity of configurations that account for panel contacts requires separate determination.

At a reference developable vertex satisfying $\bar\alpha_i\in(0,\pi)$, the local quadratic constraint near the developed state is nondegenerate because $\det\bi{M}<0$, and $\|\bm{q}\|$ at a pseudo-developed state under a smooth perturbation is proportional to $\sqrt{|K|}$ as $K\to0$.
However, a pseudo-developed state is a folded state corresponding to a local minimum configuration of $\Phi$ near the developed state; if another planar state exists at the same $K\neq0$, the global minimum $\Phi_{\min}(K)=0$ and the local minimum $\tilde\Phi_{\min}(K)$ do not coincide.

%%%%%%%%%%%%%%%%%%%%%%%%%%%%%%%%%%%%%%%%%%%%%%%%%%%%%%%%%%%%%%%%%%%%%%%%%%%%%%
%%%%%%%%%%%%%%%%%%%%%%%%%%%%%%%%%%%%%%%%%%%%%%%%%%%%%%%%%%%%%%%%%%%%%%%%%%%%%%
%%%%%%%%%%%%%%%%%%%%%%%%%%%%%%%%%%%%%%%%%%%%%%%%%%%%%%%%%%%%%%%%%%%%%%%%%%%%%%
\section{Conclusion}\label{sec:conclusion}
First, we established a bijection between folded states of degree-4 rigid-origami vertices and oriented Gram configurations.
Next, we recovered all signed fold angles and MV assignments from these configurations and described folding motion as a continuous path in this space.
We recovered signed fold-angle relations for opposite and adjacent creases, detected self-intersection of the spherical quadrilateral, and identified planar states as the only nonregular points.
We then classified folding modes from the connection types of its four sign arcs.
Under the assumptions of Sec.~\ref{sec:FoldingMode}, the three types are two disjoint closed curves, two modes whose closures meet at a planar state, and one connected closed curve.
Finally, we expressed that configuration near the developed state of a developable vertex using an exact local constraint equation and identified pseudo-developed states as folded states corresponding to configurations that locally minimize the nonplanarity measure $\Phi(\bm{q})$.
From a generalized eigenvalue problem, we derived that locally $\bm{q}\propto\sqrt{|K|}$ and $\Phi(\bm{q})\propto|K|$ at a pseudo-developed state, and that their leading coefficients are determined only by the reference developable vertex.
Furthermore, we showed that minimizing the mechanical energy of a panel-hinge model with equal stiffness selects the same direction to leading order.

\bibliography{manuscript.bib}

@article{Foschi2022,
  author    = {Foschi, Riccardo and Hull, Thomas C. and Ku, Jason S.},
  title     = {Explicit kinematic equations for degree-4 rigid origami
               vertices, {E}uclidean and non-{E}uclidean},
  journal   = {Physical Review E},
  volume    = {106},
  pages     = {055001},
  year      = {2022},
  publisher = {American Physical Society},
  doi       = {10.1103/PhysRevE.106.055001}
}

@article{Hu2023,
  author    = {Hu, Yucai and Zheng, Changjun and Bi, Chuanxing and
               Liang, Haiyi},
  title     = {Parametric solutions to the kinematics of developable
               degree-4 rigid origami vertices},
  journal   = {Proceedings of the Royal Society A},
  volume    = {479},
  number    = {2279},
  pages     = {20230319},
  year      = {2023},
  publisher = {The Royal Society},
  doi       = {10.1098/rspa.2023.0319}
}

@article{Waitukaitis2016,
  author    = {Waitukaitis, Scott and van Hecke, Martin},
  title     = {Origami building blocks: Generic and special four-vertices},
  journal   = {Physical Review E},
  volume    = {93},
  pages     = {023003},
  year      = {2016},
  publisher = {American Physical Society},
  doi       = {10.1103/PhysRevE.93.023003}
}

@article{Waitukaitis2020,
  author    = {Waitukaitis, Scott and Dieleman, Peter and van Hecke, Martin},
  title     = {Non-{E}uclidean origami},
  journal   = {Physical Review E},
  volume    = {102},
  pages     = {031001},
  year      = {2020},
  publisher = {American Physical Society},
  doi       = {10.1103/PhysRevE.102.031001}
}

@article{Berry2020,
  author    = {Berry, M. and Lee-Trimble, M. E. and Santangelo, C. D.},
  title     = {Topological transitions in the configuration space of
               non-{E}uclidean origami},
  journal   = {Physical Review E},
  volume    = {101},
  pages     = {043003},
  year      = {2020},
  publisher = {American Physical Society},
  doi       = {10.1103/PhysRevE.101.043003}
}

@misc{He2024,
  author        = {He, Zeyuan and Hayakawa, Kentaro and Ohsaki, Makoto},
  title         = {Real and complexified configuration spaces for spherical 4-bar linkages},
  year          = {2024},
  eprint        = {2308.03765},
  archivePrefix = {arXiv},
  type          = {arXiv},
  note          = {2308.03765},
  doi           = {10.48550/arXiv.2308.03765}
}

@misc{He2025,
  title={Infinitely refinable generalization of quad-mesh rigid origami: from linear and equimodular couplings}, 
  author={He, Zeyuan and Hayakawa. Kentaro and Ohsaki, Makoto},
  year={2025},
  eprint={2412.04298},
  archivePrefix={arXiv},
  primaryClass={math.MG},
  doi={10.48550/arXiv.2412.04298}, 
}

@article{Hull2025,
  author    = {Hull, Thomas C.},
  title     = {A rigid origami elliptic-hyperbolic vertex duality},
  journal   = {Results in Mathematics},
  volume    = {80},
  year      = {2025},
  publisher = {Springer},
  doi       = {10.1007/s00025-025-02457-8}
}

@article{Walker2026,
  title={Spherical image analysis of origami and kirigami},
  author={Walker, MG and Dias, MA},
  journal={Proceedings of the Royal Society A},
  volume={482},
  number={2337},
  pages={20250820},
  year={2026},
  publisher={The Royal Society},
  doi     = {10.1098/rspa.2025.0820}
}

@article{He2019,
  title={On rigid origami {I}: piecewise-planar paper with straight-line creases},
  author={He, Zeyuan and Guest, Simon D},
  journal={Proceedings of the Royal Society A},
  volume={475},
  number={2232},
  pages={20190215},
  year={2019},
  publisher={JSTOR},
  doi = {10.1098/rspa.2019.0215}
}

@article{Hu2026,
  author  = {Hu, Yucai and Lin, Licheng and Zheng, Changjun and Bi, Chuanxing},
  title   = {Lorentz transformation for the kinematics of degree-4 rigid origami vertices and compatibility of rigid-foldable polygons},
  journal = {International Journal of Solids and Structures},
  volume  = {325},
  pages   = {113698},
  year    = {2026},
  doi     = {10.1016/j.ijsolstr.2025.113698}
}

@article{Wu2010,
  title={Modelling rigid origami with quaternions and dual quaternions},
  author={Wu, Weina and You, Zhong},
  journal = {Proceedings of the Royal Society A},
  volume = {466},
  number = {2119},
  pages={2155--2174},
  year={2010},
  publisher={JSTOR},
  doi = {10.1098/rspa.2009.0625}
}

@article{Lechenault2014,
  title={Mechanical response of a creased sheet},
  author={Lechenault, Frederic and Thiria, Benjamin and Adda-Bedia, Mokhtar},
  journal={Physical Review Letters},
  volume={112},
  number={24},
  pages={244301},
  year={2014},
  publisher={APS},
  doi = {10.1103/PhysRevLett.112.244301}
}

@article{Brunck2016,
  title={Elastic theory of origami-based metamaterials},
  author={Brunck, V and Lechenault, Frederic and Reid, Austin and Adda-Bedia, Mokhtar},
  journal={Physical Review E},
  volume={93},
  pages={033005},
  year={2016},
  publisher={APS},
  doi = {10.1103/PhysRevE.93.033005}
}

@article{Huffman1976,
  title={Curvature and creases: A primer on paper},
  author={Huffman, David A},
  journal={IEEE Transactions on computers},
  volume={C-25},
  number={10},
  pages={1010--1019},
  year={1976},
  publisher={IEEE},
  doi = {10.1109/TC.1976.1674542}
}

@article{Hull1994,
  title={On the mathematics of flat origamis},
  author={Hull, Thomas},
  journal={Congressus Numerantium},
  volume = {100},
  pages={215--224},
  year={1994},
  publisher={UTILITAS MATHEMATICA PUBLISHING INC}
}

@article{Belcastro2002,
  title={Modelling the folding of paper into three dimensions using affine transformations},
  author={Belcastro, Sarah-Marie and Hull, Thomas C},
  journal={Linear Algebra and its Applications},
  volume={348},
  pages={273--282},
  year={2002},
  publisher={Elsevier},
  doi = {10.1016/S0024-3795(01)00608-5}
}

@article{Fang2016,
  title={Uncovering the deformation mechanisms of origami metamaterials by introducing generic degree-four vertices},
  author={Fang, Hongbin and Li, Suyi and Ji, Huimin and Wang, KW},
  journal={Physical Review E},
  volume={94},
  number={4},
  pages={043002},
  year={2016},
  publisher={APS},
  doi = {10.1103/PhysRevE.94.043002}
}

@article{Zou2024,
  title={Kinematics and dynamics of non-developable origami},
  author={Zou, Yu and Feng, Fan and Liu, Ke and Lv, Pengyu and Duan, Huiling},
  journal={Proceedings of the Royal Society A},
  volume={480},
  number={2282},
  pages={20230610},
  year={2024},
  publisher={The Royal Society},
  doi={10.1098/rspa.2023.0610}
}

@article{Grasinger2024,
  title={Lagrangian approach to origami vertex analysis: kinematics},
  author={Grasinger, Matthew and Gillman, Andrew and Buskohl, Philip R},
  journal={Philosophical Transactions of the Royal Society A},
  volume={382},
  number={2283},
  pages={20240203},
  year={2024},
  publisher={The Royal Society},
  doi={10.1098/rsta.2024.0203}
}

@article{Zimmermann2020,
  title={Rigid and flat foldability of a degree-four vertex in origami},
  author={Zimmermann, Luca and Stankovi{\'c}, Tino},
  journal={Journal of Mechanisms and Robotics},
  volume={12},
  number={1},
  pages={011004},
  year={2020},
  publisher={American Society of Mechanical Engineers},
  doi={10.1115/1.4044737}
}

@article{Fang2016self,
  title={Self-locking degree-4 vertex origami structures},
  author={Fang, Hongbin and Li, Suyi and Wang, KW},
  journal={Proceedings of the Royal Society A},
  volume={472},
  number={2195},
  pages={20160682},
  year={2016},
  doi={10.1098/rspa.2016.0682}
}

@article{He2020,
  title = {On rigid origami {II}: quadrilateral creased papers},
  author = {He, Zeyuan and Guest, Simon D},
  journal = {Proceedings of the Royal Society A},
  volume = {476},
  number = {2237},
  pages = {20200020},
  year = {2020},
  doi={10.1098/rspa.2020.0020}
}

@article{He2022,
  title={On rigid origami {III}: local rigidity analysis},
  author={He, Zeyuan and Guest, Simon D},
  journal={Proceedings of the Royal Society A},
  volume={478},
  number={2258},
  pages={20210589},
  year={2022},
  doi={10.1098/rspa.2021.0589}
}

@article{Izmestiev2023,
  title={Deformation of quadrilaterals and addition on elliptic curves},
  author={Izmestiev, Ivan Veniaminovich},
  journal={Moscow Mathematical Journal},
  volume={23},
  number={2},
  pages={205--242},
  year={2023},
  doi={10.17323/1609-4514-2023-23-2-205-242}
}

@techreport{Khimshiashvili2011,
  title={Extremal configurations of polygonal linkages},
  author={Khimshiashvili, Giorgi and Panina, Gaiane and Siersma, Dirk and Zhukova, Alena},
  institution={Mathematisches Forschungsinstitut Oberwolfach},
  type={Oberwolfach Preprint},
  number={OWP-2011-24},
  year={2011},
  doi={10.14760/OWP-2011-24}
}

@article{Waddle2026,
  title={Spherical friezes},
  author={Waddle, Katie},
  journal={Selecta Mathematica},
  volume={32},
  pages={92},
  year={2026},
  doi={10.1007/s00029-026-01199-x}
}

@misc{Nelson2026,
  title={{Banchoff} curvature and realisation moduli of piecewise-affine arrangement immersions},
  author={Nelson, William},
  year={2026},
  eprint={2611.22976},
  archivePrefix={arXiv},
  primaryClass={math.MG},
  doi={10.48550/arXiv.2611.22976}
}

@article{Imada2025,
  title={Maxwell origami tube},
  author={Imada, Rinki and Tachi, Tomohiro},
  journal={Physical Review Research},
  volume={7},
  pages={013032},
  year={2025},
  doi={10.1103/PhysRevResearch.7.013032}
}

@article{Miura1970,
  title={Proposition of pseudo-cylindrical concave polyhedral shells},
  author={Miura, Koryo},
  journal={Proceedings of IASS Symposium on Folded Plates and Prismatic Structures},
  year={1970}
}

\end{document}